\documentclass[aps,prl,reprint,superscriptaddress,nofootinbib,amsmath,amssymb]{revtex4-2}

\usepackage[T1]{fontenc}
\usepackage[utf8]{inputenc}
\usepackage{bm}
\usepackage{microtype}
\usepackage{tikz}
\usetikzlibrary{positioning,arrows.meta}
\usepackage[colorlinks=true,citecolor=blue,linkcolor=blue,urlcolor=blue]{hyperref}

\newcommand{\dd}{\mathrm{d}}
\newcommand{\cA}{\mathcal{A}}
\newcommand{\cC}{\mathcal{C}}
\newcommand{\cE}{\mathcal{E}}
\newcommand{\cH}{\mathcal{H}}
\newcommand{\cL}{\mathcal{L}}
\newcommand{\cN}{\mathcal{N}}
\newcommand{\cO}{\mathcal{O}}
\newcommand{\cV}{\mathcal{V}}
\newcommand{\cR}{{}^{(3)}\!R}
\newcommand{\cQ}{{}^{(3)}\!Q}
\newcommand{\cQt}{{}^{(3)}\!\tilde{Q}}

\begin{document}
	
	\title{Dynamical degrees of freedom in nonlinear $f(Q)$ gravity}
	
	\author{Jin-Jian Song}
	\affiliation{School of Physics, Sun Yat-sen University, Guangzhou 510275, China}
	
	\author{Jia-Jun Chen}
	\affiliation{School of Physics, Sun Yat-sen University, Guangzhou 510275, China}
	
	\author{Xian Gao}
	\email[Corresponding author: ]{gaoxian@mail.sysu.edu.cn}
	\affiliation{School of Physics, Sun Yat-sen University, Guangzhou 510275, China}
	\affiliation{Guangdong Provincial Key Laboratory of Quantum Metrology and Sensing,\\ Sun Yat-sen University, Zhuhai 519082, China}
	
	\date{December 24, 2026}
	
	\begin{abstract}
		We show that nonlinear $f(Q)$ gravity generically has eight dynamical degrees of freedom (DOFs), although the metric kinetic matrix has rank seven. In the coincident gauge, terms linear in velocities produce nonvanishing brackets among primary constraints, leaving one secondary constraint so the eighth DOF survives. Nonlinear phase space reduction yields all eight pairs of conjugate variables and shows that the reduced Hamiltonian is unbounded from below. We realize this case on a vacuum Bianchi~I solution, explain its absence on flat FLRW backgrounds, and reconcile previous counts.
	\end{abstract}

	\maketitle
	
	
	\emph{Introduction.}---Consider a four-dimensional gravity theory without gauge symmetries, in which the kinetic matrix for the ten metric components has rank seven. One may naively expect that the theory has at most seven dynamical degrees of freedom (DOFs). Indeed, a kinetic matrix of rank seven implies three primary constraints. If each generates an independent secondary constraint and all six are second class, one is left with $(20-6)/2 = 7$ DOFs.
	
	However, not all primary constraints necessarily generate secondary constraints. Terms linear in velocities do not enter the kinetic matrix, yet they contribute to the conjugate momenta and can produce nonvanishing Poisson brackets among primary constraints. If this happens for a pair of primary constraints, their consistency conditions fix two Lagrange multipliers instead of generating two secondary constraints. Consequently, the number of DOFs can exceed the rank of the kinetic matrix. In fact, the distinction between the degeneracy condition and the consistency condition is essential in constructing gravity theories with a desired number of DOFs~\cite{Gao:2018znj,Gao:2019lpz}.
	
	Here we show that precisely this mechanism operates in nonlinear $f(Q)$ gravity, a generalization of the symmetric teleparallel equivalent of general relativity (STEGR)~\cite{Nester:1998mp,BeltranJimenez:2017tkd} (see Ref.~\cite{Heisenberg:2023lru} for a review), where $Q$ is the nonmetricity scalar of a flat, torsion-free connection. While the action linear in $Q$ differs from the Einstein--Hilbert action by a boundary term, in nonlinear $f(Q)$ gravity the velocities of the lapse and shift cannot in general be removed by integrations by parts in the coincident gauge. As a result, the lapse and shift may contribute additional dynamical DOFs.
	
	Over the past several years, conflicting DOF counts of nonlinear $f(Q)$ gravity have been reported. Early Arnowitt--Deser--Misner (ADM) estimates gave an upper bound of six~\cite{BeltranJimenez:2019tme,DAmbrosio:2020nqu}. The first coincident-gauge Hamiltonian analysis found eight DOFs~\cite{Hu:2022anq}, but was challenged by Ref.~\cite{DAmbrosio:2023asf}, which found multiplier derivatives in primary consistency equations, argued that the Dirac--Bergmann algorithm fails for teleparallel theories, and inferred an upper bound of seven from the kinetic matrix of rank seven. Subsequent Hamiltonian studies reported six DOFs (with a conditional seven-DOF case)~\cite{Tomonari:2023wcs} or argued that the extra scalar does not propagate~\cite{Hu:2023gui}. Meanwhile, perturbations on spatially flat Friedmann--Lema\^{\i}tre--Robertson--Walker (FLRW) backgrounds with nontrivial connections found up to seven gravitational DOFs, with ghost or strong-coupling pathologies depending on the connection branch~\cite{Gomes:2023tur,Heisenberg:2023wgk,Rao:2023nip}, seemingly saturating the bound of seven~\cite{Zhao:2024mqq}. A count of seven DOFs or an upper bound of seven was also reported in a direct differential-equation count~\cite{Heisenberg:2025fxc}, a pure $f(Q)$ limit of quadratic scalar-nonmetricity gravity~\cite{Chen:2025mhu}, and a recent scalar-tensor reformulation arguing for at most $6+1=7$ DOFs~\cite{BeltranJimenez:2026wja}.
	
	In this Letter, we show that nonlinear $f(Q)$ gravity ($f'f''\neq 0$) generically has eight dynamical DOFs. We perform a complete Hamiltonian analysis, identify all eight pairs of conjugate variables via nonlinear phase space reduction, and prove that the reduced Hamiltonian is generally unbounded from below. We then check the eight DOFs perturbatively on an inhomogeneous initial slice, realize the eight-DOF case on a vacuum Bianchi~I solution, explain why the eighth DOF disappears on spatially flat FLRW backgrounds, and reconcile previous counts. We work in four dimensions with metric signature $(-,+,+,+)$ and units $M_{\rm Pl}^2/2 = 1$.
	
	
	\emph{Nonlinear Hamiltonian analysis.}---In symmetric teleparallel gravity with $S = -\int\dd^4x\sqrt{-g}\,f(Q)$, a flat, torsion-free connection is locally parameterized by four St\"uckelberg scalars $\xi^\alpha$ with $\det(\partial_\mu\xi^\alpha)\neq 0$~\cite{BeltranJimenez:2017tkd,Heisenberg:2023lru}. By diffeomorphism invariance, the Levi-Civita divergence of the metric field equations is proportional to the $\xi^\alpha$ equations contracted with the invertible matrix $\partial_\nu\xi^\alpha$. In vacuum, the metric equations thus automatically imply the connection equations, so we may fix the coincident gauge $\xi^\alpha = x^\alpha$ ($\Gamma^\lambda{}_{\mu\nu} = 0$) at the action level without losing any independent equations of motion. There are no local gauge symmetries left.
	
	In the coincident gauge, $Q_{\alpha\mu\nu} = \partial_\alpha g_{\mu\nu}$, $Q_\alpha = g^{\mu\nu}Q_{\alpha\mu\nu}$, and $\tilde{Q}_\alpha = g^{\mu\nu}Q_{\mu\alpha\nu}$. The nonmetricity scalar is defined by
	\begin{align}
		Q &\equiv \frac{1}{4}Q_{\alpha\mu\nu}Q^{\alpha\mu\nu} - \frac{1}{2}Q_{\alpha\mu\nu}Q^{\mu\nu\alpha} \nonumber\\
		&\quad - \frac{1}{4}Q_\alpha Q^\alpha + \frac{1}{2}Q_\alpha\tilde{Q}^\alpha,
	\end{align}
	which satisfies $Q = -\mathring{R} - \mathring{\nabla}_\mu(Q^\mu - \tilde{Q}^\mu)$ (with rings denoting Levi-Civita quantities), so $f(Q)=Q$ recovers general relativity with positive kinetic sign. For $f'f''\neq 0$, introducing $\phi = f'(q)$ (locally inverted as $q=q(\phi)$) and $U(\phi) \equiv \phi q(\phi) - f(q(\phi))$ ($U'(\phi)=q(\phi)$) yields the equivalent scalar-nonmetricity action
	\begin{equation}
		S[g,\phi] = \int \dd^4x\,\sqrt{-g}\left[ -\phi\, Q + U(\phi) \right],
		\label{eq:aux-action}
	\end{equation}
	whose $\phi$-variation enforces $Q = q(\phi)$ and recovers $\phi = f'(Q)$.
	
	We perform a $3+1$ ADM decomposition on spacelike slices with configuration variables $(N, N^i, h_{ij}, \phi)$ ($N>0$, $h\equiv\det h_{ij}>0$, $N_i \equiv h_{ij}N^j$) and extrinsic curvature $K_{ij} = \frac{1}{2N}(\dot{h}_{ij} - \mathrm{D}_i N_j - \mathrm{D}_j N_i)$, where $\mathrm{D}_i$ is the spatial Levi-Civita derivative. As detailed in Appendix~\ref{app:dirac}, combining the Gauss--Codazzi relation with $Q = -\mathring{R} - \mathring{\nabla}_\mu(Q^\mu-\tilde{Q}^\mu)$ cancels $\dot{N}$, $\dot{h}_{ij}$, and $\partial_i N$ inside the boundary vector and yields, up to boundary terms, the Lagrangian density
	\begin{align}
		\cL &= N\sqrt{h}\,\phi\left(\cR + K_{ij}K^{ij} - K^2\right) \nonumber\\
		&\quad + N\sqrt{h}\left[U(\phi) - U^i\partial_i\phi\right] \nonumber\\
		&\quad + \sigma\left[(\partial_i N^i)\dot{\phi} - (\partial_i\phi)(\dot{N}^i + X^i)\right],
		\label{eq:Lbulk}
	\end{align}
	where $\sigma \equiv \sqrt{h}/N$, $X^i \equiv N^i\partial_j N^j - N^j\partial_j N^i$, and $U^i \equiv h^{-1}\partial_j(h h^{ij})$.
	
	In the 22-dimensional phase space of $(N,\allowbreak N^i,\allowbreak h_{ij},\allowbreak \phi)$ and conjugate momenta $(\pi_N,\allowbreak \pi_i,\allowbreak \pi^{ij},\allowbreak \pi_\phi)$, we obtain $\pi^{ij} = \sqrt{h}\,\phi(K^{ij} - K h^{ij})$, which uniquely determines $\dot{h}_{ij}$ for $\phi\neq 0$, together with five primary constraints:
	\begin{align}
		\Phi_N &\equiv \pi_N \approx 0, \qquad \Phi_\phi \equiv \pi_\phi - \sigma\partial_i N^i \approx 0, \nonumber\\
		\Phi_i &\equiv \pi_i + \sigma\partial_i\phi \approx 0.
		\label{eq:primaries}
	\end{align}
	Defining $J_i \equiv 2 h_{ij} \mathrm{D}_k\pi^{kj}$ (with $\mathrm{D}_k$ acting on the weight-$+1$ density $\pi^{kj}$) and discarding spatial boundary terms, the canonical Hamiltonian is
	\begin{align}
		H_C &= \int\dd^3x\bigg[\frac{N}{\sqrt{h}\,\phi}\left(\pi_{ij}\pi^{ij}-\frac{1}{2}\pi^2\right) - N^i J_i \nonumber\\
		&\quad - N\sqrt{h}\left(\phi\,\cR + U(\phi) - U^i\partial_i\phi\right) + \sigma X^i\partial_i\phi \bigg],
		\label{eq:HC}
	\end{align}
	with $\pi \equiv h_{ij}\pi^{ij}$ and total Hamiltonian $H_T = H_C + \int\dd^3x\,(u_N \Phi_N + u^i \Phi_i + u_\phi \Phi_\phi)$.
	
	Smearing $\Phi_i$ and $\Phi_\phi$ with independent smooth smearing functions $\beta^i$ and $\gamma$ (vanishing at spatial infinity), the mixed bracket between $\Phi_V[\beta] = \int\dd^3x\,\beta^i\Phi_i$ and $\Phi_\phi[\gamma] = \int\dd^3x\,\gamma\Phi_\phi$ receives contributions from both $(\phi,\pi_\phi)$ and $(N^i,\pi_i)$. Using $\gamma\,\partial_i(\beta^i\sigma) + \beta^i\,\partial_i(\gamma\sigma) = \partial_i(\beta^i\gamma\sigma) + \beta^i\gamma\,\partial_i\sigma$, all derivatives of the smearing functions cancel into a boundary term:
	\begin{align}
		\{\Phi_V[\beta], \Phi_\phi[\gamma]\} &= -\int\dd^3x\left[\gamma\,\partial_i(\beta^i\sigma) + \beta^i\,\partial_i(\gamma\sigma)\right] \nonumber\\
		&= -\int\dd^3x\,\beta^i\gamma\,\partial_i\sigma.
		\label{eq:mixed-bracket}
	\end{align}
	Ordering $\Phi_A = (\Phi_N,\allowbreak \Phi_1,\allowbreak \Phi_2,\allowbreak \Phi_3,\allowbreak \Phi_\phi)^{\mathsf{T}}$, the primary brackets read $\{\Phi_A(\vec{x}),\allowbreak \Phi_B(\vec{y})\} = \Omega_{AB}(\vec{x})\delta^{(3)}(\vec{x}-\vec{y})$ with
	\begin{equation}
		\Omega_{AB} = \begin{pmatrix}
			0 & A_j & B \\
			-A_i & 0_{3\times 3} & C_i \\
			-B & -C_j & 0
		\end{pmatrix},
		\label{eq:Omega-ham}
	\end{equation}
	where $A_i \equiv \frac{\sigma}{N}\partial_i\phi$, $B \equiv -\frac{\sigma}{N}\partial_k N^k$, and $C_i \equiv -\partial_i\sigma$.
	
	Since $\Omega_{AB}$ contains no spatial derivatives acting on the Lagrange multipliers, the primary consistency conditions $\dot{\Phi}_A \approx \cC_A + \Omega_{AB} u^B \approx 0$ ($\cC_A \equiv \{\Phi_A, H_C\}$) are algebraic equations for the multipliers. Introducing $w^i \equiv \epsilon^{ijk}(\partial_j\phi)(\partial_k\sigma)$ ($\epsilon^{123}=1$), which obeys $w^i\partial_i\phi = w^i\partial_i\sigma = \partial_i w^i = 0$, we see that $\Omega_{AB}$ has maximal rank four whenever $\nabla\phi$ and $\nabla\sigma$ are nonparallel ($w^i \neq 0$), since deleting row and column $\Phi_k$ leaves determinant $(\frac{\sigma}{N}w^k)^2 > 0$ for $w^k\neq 0$. Its null eigenvector, unique up to normalization, is $(0, w^1, w^2, w^3, 0)^{\mathsf{T}}$. Primary consistency fixes four multiplier combinations algebraically, leaving one undetermined multiplier $\lambda(\vec{x})$ along $w^i$ ($u^i = u_\perp^i + \lambda w^i$), and contracting $\cC_i = \{\Phi_i, H_C\}$ with $w^i$ produces one secondary constraint:
	\begin{equation}
		\Psi \equiv w^i \cC_i = w^i\left[J_i + 2\sigma\,(\partial_i N^k)\partial_k\phi\right] \approx 0.
		\label{eq:secondary}
	\end{equation}
	
	Writing $H_T = \widehat{H}_T + \tilde{\Phi}_w[\lambda]$ with $\tilde{\Phi}_w[\lambda] \equiv \int\dd^3x\,\lambda w^i\Phi_i$, preservation of $\Psi$ requires $\dot{\Psi}[\eta] = \{\Psi[\eta], \widehat{H}_T\} - \{\tilde{\Phi}_w[\lambda], \Psi[\eta]\} \approx 0$. On $\Phi_i\approx 0$, variations of $\tilde{\Phi}_w[\lambda]$ with respect to $(N, h_{ij})$ vanish weakly and $\Psi$ is independent of $(\pi_N,\pi_i,\pi_\phi)$, so only $(N^k,\pi_k)$ contributes:
	\begin{align}
		\{\tilde{\Phi}_w[\lambda], \Psi[\eta]\} &\approx -\int\dd^3x\,2\eta\sigma\,w^i(\partial_k\phi)\,\partial_i(\lambda w^k) \nonumber\\
		&= \int\dd^3x\,\cA\,\lambda\eta,
		\label{eq:closure-bracket}
	\end{align}
	where $\cA \equiv 2\sigma\kappa$ and $\kappa \equiv w^i w^j \partial_i\partial_j\phi$. In Eq.~\eqref{eq:closure-bracket}, upon expanding $\partial_i(\lambda w^k)$, the term $(w^i\partial_i\lambda)(w^k\partial_k\phi)$ vanishes identically, while $\partial_i(w^k\partial_k\phi)=0$ gives $(\partial_i w^k)\partial_k\phi = -w^k\partial_i\partial_k\phi$. Moreover, $\kappa = f'' w^i w^j\partial_i\partial_j Q$ via $w^i\partial_i Q = 0$, so explicit $f'''$ terms drop out identically. For $\kappa\neq 0$, $\dot{\Psi} \approx \{\Psi,\widehat{H}_T\} - \cA\lambda \approx 0$ algebraically fixes $\lambda$, closing the algorithm with six constraints $(\Phi_N,\Phi_i,\Phi_\phi,\Psi)$. As shown in Appendix~\ref{app:dirac}, the $6\times 6$ Dirac matrix is explicitly invertible whenever $w^i\neq 0$ and $\kappa\neq 0$, despite first-order spatial derivatives. All six constraints are therefore second class, giving $\cN_{\rm DOF} = \frac{1}{2}(22 - 2\times 0 - 6) = 8$ dynamical DOFs in the generic case ($f'f''\neq 0$, $w^i\neq 0$, $\kappa\neq 0$).

	
	\emph{Phase space reduction and unbounded Hamiltonian.}---To identify all eight DOFs explicitly, we perform a Legendre transform only on $K_{ij}\to\pi^{ij}$ in Eq.~\eqref{eq:Lbulk} (with $N=\sqrt{h}/\sigma$), obtaining the phase space Lagrangian density $\cL_{\rm ps} = \pi^{ij}\dot h_{ij} + \sigma[(\partial_i N^i)\dot\phi - (\partial_i\phi)\dot N^i] - \cH_C$, where $\cH_C$ is the integrand of Eq.~\eqref{eq:HC}. Defining
	\begin{equation}
		u \equiv N^i\partial_i\phi, \qquad v \equiv N^i\partial_i\sigma,
		\label{eq:uv-def}
	\end{equation}
	we have, after integrations by parts in space and time,
	\begin{align}
		\sigma\left[(\partial_i N^i)\dot{\phi} - (\partial_i\phi)\dot{N}^i\right] &\simeq u\dot{\sigma} - v\dot{\phi}, \label{eq:uv-kin}\\
		-\sigma X^i\partial_i\phi &\simeq uv + 2\sigma N^i\partial_i u \nonumber\\
		&\quad - \sigma N^i N^j\partial_i\partial_j\phi,
		\label{eq:uv-pot}
	\end{align}
	using $(\partial_k\phi)\partial_i N^k = \partial_i u - N^k\partial_i\partial_k\phi$. For $w^i\neq 0$ (say $w^y\neq 0$), solving $(u,v,N^y)$ for $(N^x,N^y,N^z)$ is a purely algebraic linear system with determinant $w^y\neq 0$, requiring neither time derivatives nor the inversion of spatial differential operators. Since $w^i\partial_i\phi=w^i\partial_i\sigma=0$, the general solution of Eq.~\eqref{eq:uv-def} at fixed $(u,v)$ reads $N^i = N_0^i + \zeta w^i$, where $N_0^i$ is a particular solution. Up to total derivatives, the remaining shift parameter $\zeta$ enters $\cL_{\rm ps}$ algebraically,
	\begin{equation}
		\cL_{\rm ps}[N_0 + \zeta w] - \cL_{\rm ps}[N_0] = \zeta\Psi_0 - \sigma\kappa\,\zeta^2,
		\label{eq:nl-elim}
	\end{equation}
	where $\Psi_0 \equiv w^i[J_i + 2\sigma(\partial_i N_0^k)\partial_k\phi]$. The equation of motion $\partial\cL_{\rm ps}/\partial\zeta = \Psi_0 - 2\sigma\kappa\zeta = 0$ is precisely the secondary constraint~\eqref{eq:secondary}, with $\partial^2\cL_{\rm ps}/\partial\zeta^2 = -2\sigma\kappa = -\cA$. For $\kappa\neq 0$, eliminating $\zeta = \Psi_0/(2\sigma\kappa)$ adds $+\Psi_0^2/(4\sigma\kappa)$ to $\cL_{\rm ps}[N_0]$ without altering any velocity term. This yields an unconstrained nonlinear phase space Lagrangian with eight pairs of conjugate variables: $(h_{ij},\pi^{ij})$, $(\sigma, u)$, and $(\phi, -v)$. As verified in Appendix~\ref{app:dirac}, in the 20-dimensional pure-metric formulation $S=-\int\dd^4x\sqrt{-g}\,f(Q)$, the rank-seven kinetic matrix gives three primary constraints whose $3\times 3$ bracket matrix has rank two for $w^i\neq 0$; the remaining combination yields Eq.~\eqref{eq:secondary}, giving $(20-4)/2=8$ DOFs with $(\sigma, u)$ supplying the eighth DOF.

	We now show that the nonlinear reduced Hamiltonian is unbounded from below whenever $f'f''\neq 0$, $w^i\neq 0$, and $\kappa\neq 0$. Fix $(h_{ij},\pi^{ij},\sigma,\phi)$ and vary $(u,v)$ by $C(\delta u,\delta v)$, with $\delta u$ and $\delta v$ vanishing outside a bounded region lying within the domain where $w^i\neq 0$ and $\kappa\neq 0$. Using $(\partial_i N^j)\partial_j\phi=\partial_i u-N^j\partial_i\partial_j\phi$ in Eq.~\eqref{eq:secondary}, the shift varies by $C\delta N^i$ satisfying $\delta N^i\partial_i\phi = \delta u$, $\delta N^i\partial_i\sigma = \delta v$, and $w^i\delta N^j\partial_i\partial_j\phi = w^i\partial_i\delta u$. Since the determinant of this linear system is $\kappa$, $\delta N^i$ is uniquely determined and all constraints hold for any $C$. From Eqs.~\eqref{eq:HC} and~\eqref{eq:uv-pot}, the change $\Delta H_{\rm red}$ is at most quadratic in $C$, with quadratic coefficient
	\begin{align}
		H_2 = \int\dd^3x\big[&\sigma\delta N^i\delta N^j\partial_i\partial_j\phi - \delta u\,\delta v \nonumber\\
		&- 2\sigma\delta N^i\partial_i\delta u\big].
		\label{eq:H2-unb}
	\end{align}
	Notice that $\delta N^i$ involves derivatives of $\delta u$ only along $w^i$, whereas the last term in Eq.~\eqref{eq:H2-unb} also involves derivatives transverse to $w^i$. Since $w^i\partial_i\sigma=0$, we choose two variations $(\delta_1u,\delta_1v)=\chi(\cos(k\sigma),-\sin(k\sigma))$ and $(\delta_2u,\delta_2v)=\chi(\sin(k\sigma),\cos(k\sigma))$, where $\chi$ is a nonzero smooth function vanishing outside that bounded region. Here $w^i\partial_i$ acts only on $\chi$, so $(\delta_1N^i,\delta_2N^i)$ rotates by the same angle $k\sigma$ as $(\delta_1u,\delta_2u)$, making the sum of the first two terms in $H_2$ over $a=1,2$ independent of $k$. In the last term, differentiating the phase in $\partial_i\delta_a u$ yields $k\,\delta_a v\,\partial_i\sigma$; using $\delta_a N^i\partial_i\sigma=\delta_a v$ and $\sum_a(\delta_a v)^2=\chi^2$, we obtain
	\begin{equation}
		\sum_{a=1}^2\big[H_{2,a}(k)-H_{2,a}(0)\big]
		=-2k\int\dd^3x\,\sigma\chi^2.
		\label{eq:unb-sum}
	\end{equation}
	Since $\sigma>0$, at least one of the two directions gives $H_2<0$ for sufficiently large positive $k$. Fixing such a $k$ and taking $|C|\to\infty$ along that direction drives $\Delta H_{\rm red}\to-\infty$.
	
	
	\emph{Perturbations on an inhomogeneous slice.}---As a perturbative check displaying all eight DOFs explicitly, we consider $f(Q) = Q + \frac{1}{2}Q^2$ (setting the quadratic mass scale to unity), where $q \equiv \phi - 1$ and $U(\phi) = \frac{1}{2}q^2$. Starting from $\cL_{\rm ps}[h_{ij},\pi^{ij},\sigma,\phi,N^i]$\footnote{See Supplemental Material for details of the background consistency and quadratic perturbation expansion on the inhomogeneous slice.}, we choose the inhomogeneous background at $t=0$ in a neighborhood $\mathcal{U}$ of the origin as
	\begin{align}
		\bar{h}_{ij}\big|_0 &= \delta_{ij}, \qquad \bar{\pi}^{ij}\big|_0 = 0, \qquad \bar{N}^i\big|_0 = 0, \nonumber\\
		\bar{\sigma}\big|_0 &= 1 + \epsilon z, \qquad \bar{\phi}\big|_0 = 2 + \alpha x + \frac{1}{2}\beta y^2,
		\label{eq:bg-slice}
	\end{align}
	with nonzero constants $\epsilon,\alpha,\beta$ obeying $|\epsilon z| < \frac{1}{2}$ and $\bar{q}|_0 \equiv \bar{\phi}|_0 - 1 > 0$ in $\mathcal{U}$. This gives $\bar{w}^i|_0 = (\beta\epsilon y,-\alpha\epsilon,0) \neq 0$ and $\bar{\kappa}|_0 = \alpha^2\epsilon^2\beta \neq 0$, while Eq.~\eqref{eq:primaries} and $\bar{\Psi}|_0 = 0$ hold throughout $\mathcal{U}$. As verified in the Supplemental Material, the $t=0$ field equations are consistent and fix $\bar{\dot{h}}_{ij}|_0 = \bar{\dot{\sigma}}|_0 = \bar{\dot{\phi}}|_0 = 0$ together with $\bar{\dot{N}}^i|_0 = (-\bar{q}_0^2/(2\alpha\bar{\sigma}_0^2),\, 0,\, -\bar{q}_0/(\epsilon\bar{\sigma}_0))$ (where $\bar{\sigma}_0\equiv\bar{\sigma}|_0$ and $\bar{q}_0\equiv\bar{q}|_0$), which obeys $\partial_j\bar{\dot{N}}^j|_0\equiv 0$.
	
	Assuming a smooth background solution with the initial data~\eqref{eq:bg-slice} and retaining spatial derivatives of background quantities throughout, the antisymmetric kinetic matrix $\Omega_{IJ}(t,\vec{x})$ on $(\delta\sigma,\delta\phi,\delta N^i)$ has rank four since $\bar{w}^y|_0 = -\alpha\epsilon\neq 0$. Performing the invertible algebraic field redefinition to $(q_1, p_1, q_2, p_2, \eta)$ guided by Eq.~\eqref{eq:uv-def} (explicitly given in the Supplemental Material, with $\eta \equiv \delta N^y$) removes $\eta$ from the kinetic sector. In the potential sector, retaining $[\partial_j, \partial_i\bar{\phi}]|_0 = \beta\delta_j^y\delta_i^y$ cancels all spatial derivatives on $\eta$ after integration by parts, leaving
	\begin{equation}
		\cL_\eta^{(2)}\big|_0 = -\beta\bar{\sigma}_0\,\eta^2 + 2\eta\, J_w,
		\label{eq:L-eta}
	\end{equation}
	where $J_w \equiv (\partial_i\delta\pi^{iy} - \frac{\beta y}{\alpha}\partial_i\delta\pi^{ix}) + \bar{\sigma}_0(\partial_y p_1 - \frac{\beta y}{\alpha}\partial_x p_1)$. For $\beta\bar{\sigma}_0\neq 0$, eliminating the auxiliary variable $\eta_* = (\beta\bar{\sigma}_0)^{-1}J_w$ (reproducing $\delta\Psi|_0=0$) yields the reduced quadratic Lagrangian on the initial slice,
	\begin{equation}
		\cL_{\rm eff}^{(2)}\big|_0 = \delta\pi^{ij}\delta\dot{h}_{ij} + p_1\dot{q}_1 + p_2\dot{q}_2 - \cH_{\rm eff}^{(2)}\big|_0,
		\label{eq:Leff}
	\end{equation}
	with $\cH_{\rm eff}^{(2)}|_0$ given explicitly in the Supplemental Material. We immediately see that there are eight unconstrained pairs of conjugate variables: $(\delta h_{ij},\delta\pi^{ij})$, $(q_1,p_1)$, and $(q_2,p_2)$. Taking $\beta\to 0$ (holding $\epsilon,\alpha\neq 0$) makes the eliminated term $-J_w^2/(\beta\bar{\sigma}_0)$ in $\cH_{\rm eff}^{(2)}|_0$ diverge at fixed $J_w\neq 0$, signaling possible strong coupling; at $\beta=0$, $\eta$ degenerates into a Lagrange multiplier imposing $J_w=0$, and the DOF count requires further constraint analysis.
	
	
	\emph{Bianchi~I solution and flat FLRW backgrounds.}---We now show that $w^i\neq 0$ and $\kappa\neq 0$ are realized on a vacuum solution. For $f(Q)=Q+Q^2/2$, consider
	\begin{align}
	 \bar g_{\mu\nu}\dd x^\mu\dd x^\nu
	 &=-n^2(s)\dd s^2+\sum_{i=1}^3 a_i^2(s)(\dd x^i)^2,\nonumber\\
	 \xi^0&=s+\frac{1}{2}r^2,\qquad \xi^i=x^i,
	 \label{eq:BI-metric}
	\end{align}
	where $r^2=x^2+y^2+z^2$ and $\bar\phi=\bar\phi(s)$. As shown in Appendix~\ref{app:cosmo}, the background equations admit a unique local solution with $n(0)=a_1(0)=a_3(0)=1$, $a_i'(0)=0$, and $\bar\phi(0)=2$ for any $a_2(0)>0$ (primes denote $\dd/\dd s$), where the lapse equation fixes $\bar\phi'(0)=1/[2(2+a_2^{-2}(0))]$. In coincident coordinates $(\xi^0,\xi^i)$, $s=\xi^0-r^2/2$ and
	\begin{equation}
	 \bar\sigma=\frac{a_1a_2a_3}{n}
	 \left[1-n^2\sum_i\frac{(x^i)^2}{a_i^2}\right].
	 \label{eq:BI-sigma}
	\end{equation}
	Since $\partial_i s=-x^i$ at fixed $\xi^0$, we have $\partial_i\partial_j\bar\phi=\bar\phi''x^i x^j-\bar\phi'\delta_{ij}$, so evaluating at $s=0$ via $\bar w^i\partial_i\bar\phi=0$ yields
	\begin{align}
	 \bar w^i&=2\bar\phi'(a_2^{-1}-a_2)y(-z,0,x)^i,\nonumber\\
	 \bar\kappa&=-\bar\phi'\delta_{ij}\bar w^i\bar w^j.
	 \label{eq:BI-w}
	\end{align}
	For instance, $a_2(0)=2$ gives $\bar\sigma=11/8$, $\bar w^z=-1/6$, and $\bar\kappa=-1/162$ at $(x,y,z)=(1/2,1/2,0)$, so constant-$\xi^0$ hypersurfaces are spacelike and $\bar w^i\neq 0$, $\bar\kappa\neq 0$ hold in a neighborhood of this point, yielding eight DOFs.

	Taking the isotropic limit $a_2(0)\to 1$ recovers the spatially flat FLRW background of Branch~3 below. In this limit, $\bar w^i\to 0$ and $\bar\kappa\to 0$ (while $\bar\kappa/(\bar h_{ij}\bar w^i\bar w^j)=-\bar\phi'\to -1/6$ at the above point), so $\nabla\bar\phi$ and $\nabla\bar\sigma$ become parallel and $\operatorname{rank}\Omega$ drops from four to two. This differs from the $\beta\to 0$ limit above, where $\bar w^i\neq 0$ and $\operatorname{rank}\Omega$ remains four.

	More generally, as detailed in Appendix~\ref{app:cosmo}, the flat, torsion-free connections compatible with spatial homogeneity and isotropy fall into three branches~\cite{Hohmann:2021ast,DAmbrosio:2021pnd,Gomes:2023tur,Heisenberg:2023wgk}. Transforming all three into coincident coordinates $(\xi^0,\xi^i)$ shows that $\bar{w}^i \equiv 0$ on every branch (with $\theta \equiv \partial_k\bar{N}^k$ and quadratic shift term $\cL_{\rm shift}^{(2)} \equiv -\bar{\sigma}(\delta N^i\partial_j\delta N^j - \delta N^j\partial_j\delta N^i)\partial_i\bar{\phi}$):
	\begin{itemize}
		\item \emph{Branch~1} ($c_2=c_3=0$): $\nabla\bar{\phi}=\nabla\bar{\sigma}=\vec{0}$ and $\theta=0$, giving $\operatorname{rank}\Omega = 0$. On vacuum Minkowski or de Sitter backgrounds, linear perturbations leave two tensor DOFs~\cite{BeltranJimenez:2019tme,Heisenberg:2023wgk}.
		
		\item \emph{Branch~2} ($c_3\neq 0, c_2=0$, Connection~3 of Ref.~\cite{Heisenberg:2023wgk}): $\nabla\bar{\phi}=\nabla\bar{\sigma}=\vec{0}$ and $\theta = -3/\xi^0 \neq 0$, giving $\operatorname{rank}\Omega = 2$. All three shift perturbations lie in the null space of $\Omega$ with $\cL_{\rm shift}^{(2)} = 0$, acting as Lagrange multipliers; cosmological perturbation analyses find $\le 4$ gravitational DOFs~\cite{Heisenberg:2023wgk}.
		
		\item \emph{Branch~3} ($c_2\neq 0, c_3=0$, Connection~2 of Ref.~\cite{Heisenberg:2023wgk}): both $\bar{\sigma}$ and $\bar{\phi}$ depend on $\vec{\xi}$ solely through $r^2$, forcing $\bar{w}^i\equiv 0$ while $\theta\neq 0$ near $r=0$. Thus $\operatorname{rank}\Omega \le 2$, leaving at most one extra pair. Unlike Branch~2, the two tangential shift perturbations acquire $+\bar{\sigma}\bar{\phi}'(s)|\delta\vec{N}_\perp|^2$ from $\cL_{\rm shift}^{(2)}$ (for $\bar{\phi}'\equiv\dd\bar{\phi}/\dd s\neq 0$, with $s$ defined in Appendix~\ref{app:cosmo} and $|\delta\vec{N}_\perp|^2\equiv\delta_{ij}\delta N_\perp^i\delta N_\perp^j$), and cosmological perturbation analyses find that the bound of $6+1=7$ gravitational DOFs is generically saturated~\cite{Gomes:2023tur,Heisenberg:2023wgk,Rao:2023nip}.
	\end{itemize}
	In general, $\operatorname{rank}\Omega = 4$ for $\bar{w}^i\neq 0$, $\operatorname{rank}\Omega = 2$ for $\bar{w}^i=0$ with $(\nabla\bar{\phi},\nabla\bar{\sigma},\theta)\neq 0$, and $\operatorname{rank}\Omega = 0$ only when $\nabla\bar{\phi}=\nabla\bar{\sigma}=\vec{0}$ and $\theta=0$. Since further constraints can only reduce the count, $\cN_{\rm DOF} \le 6 + \frac{1}{2}\operatorname{rank}\Omega$. Figure~\ref{fig:degeneration} summarizes these degeneration limits and FLRW counts.

	\begin{figure}[t]
	\centering
	\begin{tikzpicture}[x=1cm,y=1cm,font=\footnotesize,
	  every node/.style={inner sep=0pt,align=center},
	  flow/.style={line width=.65pt,-{Stealth[length=4.6pt,width=4.3pt]}}]
	  \definecolor{BIink}{RGB}{27,55,79}
	  \definecolor{BIteal}{RGB}{13,97,98}
	  \definecolor{BIrust}{RGB}{140,64,33}
	  \path[draw=BIink,fill=BIink!5,line width=.65pt,rounded corners=1.5pt]
	     (-4.16,0) rectangle (4.16,-1.04);
	  \node[text=BIink] at (0,-.28) {\textbf{Generic case}\quad $w^i\ne0,\ \kappa\ne0$};
	  \node at (0,-.74) {$\operatorname{rank}\Omega=4$\qquad \textbf{8 DOFs}\quad (6 spatial-metric $+$ 2 extra pairs)};
	  \draw[flow,BIrust] (-2.14,-1.04)--(-2.14,-1.84);
	  \draw[flow,BIteal] (2.14,-1.04)--(2.14,-1.84);
	  \node[anchor=east] at (-2.32,-1.44) {Initial slice};
	  \node[anchor=west] at (-1.96,-1.44) {$\beta\to0$};
	  \node[anchor=east] at (1.96,-1.44) {Bianchi~I};
	  \node[anchor=west] at (2.32,-1.44) {$a_2(0)\to 1$};
	  \path[draw=BIrust,fill=BIrust!3,line width=.55pt,rounded corners=1.5pt]
	     (-4.16,-1.86) rectangle (-.12,-3.66);
	  \path[draw=BIteal,fill=BIteal!3,line width=.55pt,rounded corners=1.5pt]
	     (.12,-1.86) rectangle (4.16,-3.66);
	  \node[text=BIrust] at (-2.14,-2.14) {\textbf{Final bracket vanishes}};
	  \node[text=BIteal] at (2.14,-2.14) {\textbf{Primary rank drops}};
	  \node at (-2.14,-2.55) {$w^i\ne 0,\quad \kappa=0$};
	  \node at ( 2.14,-2.55) {$w^i=0,\quad\kappa=0$};
	  \node at (-2.14,-2.96) {$\operatorname{rank}\Omega=4$};
	  \node at ( 2.14,-2.96) {$\operatorname{rank}\Omega=2$};
	  \node at (-2.14,-3.38) {$\zeta$ acts as a multiplier};
	  \node at ( 2.14,-3.38) {Branch~3\quad $\cN_{\rm DOF}\le 7$};
	  \draw[BIink,line width=.65pt] (-4.16,-3.98)--(4.16,-3.98);
	  \node[anchor=west,text=BIink] at (-4.04,-4.26) {\textbf{Flat FLRW}};
	  \node[text=BIink] at (-.31,-4.26) {$\operatorname{rank}\Omega$};
	  \node[text=BIink] at (1.55,-4.26) {\textbf{Bound}};
	  \node[text=BIink] at (3.33,-4.26) {\textbf{DOFs}};
	  \draw[BIink!60,line width=.4pt] (-4.16,-4.52)--(4.16,-4.52);
	  \foreach \Y/\br/\rk/\bd/\num in {4.80/3/2/7/7,5.24/2/2/7/{\le 4},5.68/1/0/6/2}{
	     \node[anchor=west] at (-4.04,-\Y) {Branch~\br};
	     \node at (-.31,-\Y) {$\rk$};
	     \node at (1.55,-\Y) {$\le\bd$};
	     \node at (3.33,-\Y) {$\num$};
	  }
	  \draw[BIink,line width=.65pt] (-4.16,-5.96)--(4.16,-5.96);
	\end{tikzpicture}
	\caption{Two limits of the generic case. At $\beta=0$ the DOF count requires further constraint analysis. The table compares the bound $6+\frac{1}{2}\operatorname{rank}\Omega$ with linear perturbation results on spatially flat FLRW backgrounds (generic case for Branch~3; vacuum Minkowski or de~Sitter for Branch~1).}
	\label{fig:degeneration}
	\end{figure}
	
	\emph{Reconciliation with previous counts.}---These results also reconcile the previous nonlinear DOF counts in the literature. First, they resolve the tension with the seven-DOF upper bounds inferred from the rank-seven metric kinetic matrix~\cite{DAmbrosio:2023asf} and the scalar-tensor reformulation~\cite{BeltranJimenez:2026wja}. In the 11-variable auxiliary formulation~\eqref{eq:aux-action}, the full kinetic matrix has rank six. Under a non-derivative invertible conformal transformation $\phi = e^{2\varphi} > 0$, $g_{\mu\nu} = e^{-2\varphi}q_{\mu\nu}$~\cite{BeltranJimenez:2026wja}, its rank is preserved and remains six, even though $6+1$ variables carry explicit quadratic velocities. Setting $\tilde{\sigma} \equiv \phi\sigma$ (with $N^i$ invariant), the terms linear in velocities~\eqref{eq:uv-kin} become
	\begin{equation}
		u\dot{\sigma} - v\dot{\phi} = 2(N^i\partial_i\varphi)\dot{\tilde{\sigma}} - 2(N^i\partial_i\tilde{\sigma})\dot{\varphi}.
		\label{eq:conformal-pair}
	\end{equation}
	Thus, the terms linear in velocities still exist after the conformal transformation and contribute to the dynamical DOFs.
	
	Second, the smeared mixed bracket~\eqref{eq:mixed-bracket} shows why the primary consistency equations of Ref.~\cite{DAmbrosio:2023asf} contain no multiplier derivatives once integrated by parts with independent smearing functions, and why a nonvanishing term $-\partial_i\sigma$ (in our variables) survives smearing in Ref.~\cite{Tomonari:2023wcs}, thereby altering the rank of the primary bracket matrix. Moreover, although Ref.~\cite{Hu:2022anq} first obtained eight DOFs in the coincident gauge, it retained an uncancelled $\partial_i\delta^{(3)}(\vec{x}-\vec{y})$ term in the mixed primary bracket and did not derive the nondegeneracy conditions $w^i\neq 0$ and $\kappa\neq 0$ needed to fix the remaining multiplier via Eq.~\eqref{eq:closure-bracket}. Whereas Ref.~\cite{Hu:2023gui} argued that constraints eliminate the scalar DOF, our coincident-gauge reduction retains $(\phi,-v)$ in the 16-dimensional reduced phase space. Similarly, in the $f(Q)$ limit of Ref.~\cite{Chen:2025mhu}, the combination of primary constraints used to generate the additional secondary constraint vanishes identically, leaving eight DOFs rather than seven.
	
	Finally, Ref.~\cite{Heisenberg:2025fxc} reported seven DOFs by attributing the reduction to four lower-order relations arising when the ten covariant metric field equations $\cE_{\mu\nu}=0$ are differentiated once. In Appendix~\ref{app:check}, we test this step directly at the origin of our slice~\eqref{eq:bg-slice} using the momentum-space linearized Einstein tensor and linearized Bianchi identities. We show that all forty once-differentiated equations are linearly independent in the third derivatives in a neighborhood of the origin, and therefore do not generate four additional lower-order relations at this step.
	
	
	\emph{Discussion.}---We have shown that four-dimensional nonlinear $f(Q)$ gravity generically has eight dynamical DOFs whenever $w^i\neq 0$ and $\kappa\neq 0$, and that its nonlinear reduced Hamiltonian is unbounded from below. Beyond $f(Q)$ gravity, the main lesson from our analysis is that the rank of the kinetic matrix is not sufficient to determine the number of dynamical DOFs~\cite{Gao:2018znj,Gao:2019lpz}. Consider a system of $n$ fields with a kinetic matrix of rank $r$, and suppose the Poisson bracket matrix of the primary constraints has rank $2m$. If the remaining $n-r-2m$ combinations of primary constraints each generate one independent secondary constraint, all constraints are second class, and secondary consistency fixes the remaining multipliers without generating further constraints, the number of DOFs is
	\begin{equation}
		\cN_{\rm DOF} = n - \frac{1}{2}\big[(n-r) + (n-r-2m)\big] = r + m.
		\label{eq:r-plus-m}
	\end{equation}
	Nonlinear $f(Q)$ gravity corresponds to $(r,m)=(7,1)$ in the metric formulation and $(r,m)=(6,2)$ in the auxiliary-scalar formulation. In both cases, the terms linear in velocities contribute dynamical DOFs not counted by the rank of the kinetic matrix.
	
	We also note that the appearance of spatial derivatives of the $\delta$-function in the Poisson brackets does not invalidate the Dirac--Bergmann algorithm: after smearing the constraints and integrating by parts, the consistency conditions may reduce to algebraic equations for the Lagrange multipliers. Furthermore, dynamical DOFs may disappear around highly symmetric backgrounds, much like the strong-coupling problem in $f(T)$ gravity~\cite{Li:2011rn,Ferraro:2018tpu,Hu:2023xcf}. In nonlinear $f(Q)$ gravity, the eighth DOF is absent on all three branches of spatially flat FLRW backgrounds, but reappears on an inhomogeneous slice and on a vacuum Bianchi~I solution, showing that background spatial derivatives play an important role in the constraint structure.
	
	Although the number of dynamical DOFs has been established at the nonlinear level, their dynamics deserves further study. In particular, the well-posedness of the initial-value problem, the dispersion relations and stability of the eight DOFs, and the behavior of the constraints in asymptotically flat spacetimes where $w^i,\kappa\to 0$ remain to be investigated.
	
	\emph{Acknowledgments.}---This work was supported by the National Natural Science Foundation of China (NSFC) under Grant No.~12475068 and the Guangdong Basic and Applied Basic Research Foundation under Grant No.~2025A1515012977. 

	%

	\onecolumngrid
	\vspace{1.0em}
	\begin{center}
		\textbf{\large End Matter}
	\end{center}
	\vspace{0.3em}
	\twocolumngrid
	\appendix
	\setcounter{secnumdepth}{1}
	
	\section{ADM decomposition, Dirac matrix, and pure-metric constraint algebra}\label{app:dirac}
	
	Combining the Gauss--Codazzi relation with $Q = -\mathring{R} - \mathring{\nabla}_\mu(Q^\mu-\tilde{Q}^\mu)$ yields $-Q = \cR + K_{ij}K^{ij} - K^2 + \mathring{\nabla}_\mu W^\mu$, where $W^\mu \equiv 2K n^\mu - 2a^\mu + Q^\mu - \tilde{Q}^\mu$ ($n^\mu$ and $a^\mu$ being the unit normal and its acceleration). Direct evaluation cancels $\dot{N}$, $\dot{h}_{ij}$, and $\partial_i N$ inside $W^\mu$:
	\begin{align}
		\sqrt{-g}\,W^0 &= -\sigma\,\partial_i N^i, \nonumber\\
		\sqrt{-g}\,W^i &= N\sqrt{h}\,U^i + \sigma(\dot{N}^i + X^i),
	\end{align}
	with $U^i \equiv \cQ^i - \cQt^i = h^{-1}\partial_j(h h^{ij})$ ($\cQ_i \equiv h^{jk}\partial_i h_{jk}$, $\cQt_i \equiv h^{jk}\partial_j h_{ki}$). Multiplying by $\phi$ and integrating $\phi\,\partial_\mu(\sqrt{-g}\,W^\mu)$ by parts gives Eq.~\eqref{eq:Lbulk}.
	
	To classify $(\Phi_N,\Phi_i,\Phi_\phi,\Psi)$, we switch to the invertible combination $\tilde{\chi} = (\tilde{\chi}_{(4)}, \tilde{\Phi}_w, \Psi)^{\mathsf{T}}$, where $\tilde{\chi}_{(4)} \equiv (\Phi_N,\allowbreak h^{ij}A_j\Phi_i,\allowbreak h^{ij}C_j\Phi_i,\allowbreak \Phi_\phi)^{\mathsf{T}}$ spans the rank-four primary block $\Omega_4$ ($\det\Omega_4 = [G_{AA}G_{CC}-G_{AC}^2]^2 > 0$, with $G_{AA}\equiv h^{ij}A_i A_j$, $G_{CC}\equiv h^{ij}C_i C_j$, $G_{AC}\equiv h^{ij}A_i C_j$). On the constraint surface, the $6\times 6$ Dirac matrix reads
	\begin{equation}
		\tilde{\mathbb{M}} \approx \begin{pmatrix}
			\Omega_4 & \mathbf{0} & \mathcal{D} \\
			\mathbf{0}^{\mathsf{T}} & 0 & \cA \\
			-\mathcal{D}^\dagger & -\cA & \cO_{\Psi\Psi}
		\end{pmatrix},
		\label{eq:Dirac-matrix}
	\end{equation}
	where $\mathcal{D}$ and $\cO_{\Psi\Psi}$ are first-order local differential operators ($\mathcal{D}^\dagger$ denoting the adjoint under spatial integration by parts). Whenever $w^i\neq 0$ and $\kappa\neq 0$, $\tilde{\mathbb{M}}$ is explicitly invertible (preserving operator ordering):
	\begin{equation}
		{\setlength{\arraycolsep}{2.5pt}
			\tilde{\mathbb{M}}^{-1} = \begin{pmatrix}
				\Omega_4^{-1} & -\Omega_4^{-1}\mathcal{D}\cA^{-1} & \mathbf{0} \\
				-\cA^{-1}\mathcal{D}^\dagger\Omega_4^{-1} & \cA^{-1}\cO_{\rm eff}\cA^{-1} & -\cA^{-1} \\
				\mathbf{0}^{\mathsf{T}} & \cA^{-1} & 0
		\end{pmatrix}},
		\label{eq:Dirac-inverse}
	\end{equation}
	with $\cO_{\rm eff} \equiv \cO_{\Psi\Psi} + \mathcal{D}^\dagger\Omega_4^{-1}\mathcal{D}$ (at most first order since $\Omega_4^{-1}$ is antisymmetric). Solving $\tilde{\mathbb{M}}\mathbf{u} = \mathbf{0}$ row by row forces $\mathbf{u}\equiv \mathbf{0}$ without inverting spatial differential operators, confirming that all six constraints are second class.
	
	In the 20-dimensional pure-metric formulation $S = -\int\dd^4x\sqrt{-g}\,f(Q)$ with variables $(h_{ij},\sigma,N^i)$, the $(\dot{\sigma},\dot{N}^i)$ terms in $-N\sqrt{h}\,Q$ are $-d\,\dot{\sigma} + r_i\dot{N}^i$ ($d \equiv \partial_k N^k$, $r_i \equiv \partial_i\sigma$). The nonlinear $f''$ term adds a rank-one outer product to the rank-six extrinsic-curvature block, raising the kinetic-matrix rank to seven whenever $d$ and $r_i$ do not all vanish. The conjugate momenta obey $\Pi_\sigma = -f'(Q)d$ and $\Pi_i = f'(Q)r_i$. Fixing $k$ with $r_k\neq 0$ and setting $F_* \equiv \Pi_k/r_k$ (no sum) yields three primary constraints,
	\begin{equation}
		C_\sigma \equiv \Pi_\sigma + F_* d \approx 0, \qquad C_I \equiv \Pi_I - r_I F_* \approx 0 \quad (I\neq k),
		\label{eq:pure-prim}
	\end{equation}
	whose only nonvanishing mutual brackets are $\{C_\sigma(\vec{x}), C_I(\vec{y})\} = -(\partial_I F_* - \frac{r_I}{r_k}\partial_k F_*)_{\vec{x}}\delta^{(3)}(\vec{x}-\vec{y})$. The $3\times 3$ primary bracket matrix has rank two for $w^i\neq 0$. Substituting Eq.~\eqref{eq:pure-prim} into the kinetic terms gives $F_*(-d\,\dot{\sigma} + r_i\dot{N}^i) \simeq (N^i\partial_i F_*)\dot{\sigma} - (N^i r_i)\dot{F}_*$, matching Eq.~\eqref{eq:uv-kin} at $F_* = \phi$, while $F_*\partial_i(\sigma X^i)\simeq -\sigma X^i\partial_i F_*$ recovers $N^iJ_i-\sigma X^i\partial_i F_*$ in $\cL_{\rm ps}$. The remaining null primary combination generates Eq.~\eqref{eq:secondary}, whose preservation fixes the last multiplier for $\kappa\neq 0$, yielding $(20-4)/2 = 8$ DOFs.
	
	\section{Bianchi~I equations and flat FLRW branches}\label{app:cosmo}

	In the coordinates $(s,x^i)$ of the Bianchi~I ansatz~\eqref{eq:BI-metric}, the only nonvanishing connection coefficients are $\Gamma^s{}_{ij}=\delta_{ij}$. Writing $H_i=a_i'/a_i$ and $V=a_1a_2a_3$, we have $Q_{sss}=-2nn'$, $Q_{sii}=2a_i^2 H_i$, and $Q_{isi}=Q_{iis}=n^2$ (no sum over $i$). Direct substitution gives
	\begin{equation}
	 Q=\frac{2}{n^2}\sum_{i<j}H_iH_j
	 -\frac{1}{Vn}\left(Vn\sum_i a_i^{-2}\right)' .
	 \label{eq:BI-Q}
	\end{equation}
	Integrating by parts yields the Lagrangian per unit coordinate volume $\cL = -\frac{2V\bar\phi}{n}\sum_{i<j}H_iH_j + Vn(U(\bar\phi) - \bar\phi'\sum_i a_i^{-2})$. Varying $n$, $\bar\phi$, and $\ln a_i$ independently gives $Q = \bar\phi - 1$ together with
	\begin{align}
	 \bar\phi'\sum_i a_i^{-2}
	 &=U(\bar\phi)+\frac{2\bar\phi}{n^2}\sum_{i<j}H_iH_j,\label{eq:BI-n}\\
	 \left(\frac{V\bar\phi}{n}\sum_{j\ne i}H_j\right)'
	 &=\frac{2V\bar\phi}{n}\sum_{j<k}H_jH_k
	 -\frac{Vn}{a_i^2}\bar\phi',\label{eq:BI-h}
	\end{align}
	using Eq.~\eqref{eq:BI-n} in Eq.~\eqref{eq:BI-h}. The off-diagonal metric equations vanish identically by reflection invariance of the spatial coordinates, and the connection equations follow from the metric and scalar equations. Equation~\eqref{eq:BI-n} fixes $\bar\phi'$, Eq.~\eqref{eq:BI-Q} with $Q=\bar\phi-1$ fixes $n'$ (since the coefficient of $n'$ in $Q$ is $-\sum_i a_i^{-2}/n$), and Eq.~\eqref{eq:BI-h} fixes each $H_i'$. Together with $a_i'=a_i H_i$, these equations form a well-defined first-order system of ordinary differential equations near the initial data in the main text, ensuring a unique local solution (with $a_1=a_2=a_3$ for $a_2(0)=1$).

	For spatially flat FLRW backgrounds in comoving coordinates $(t,x^i)$ with $\dd s^2 = -\dd t^2 + a(t)^2\delta_{ij}\dd x^i\dd x^j$, the flat, torsion-free connections invariant under spatial translations and rotations have potentially nonzero components $\Gamma^0{}_{00}=c_1(t)$, $\Gamma^0{}_{ij}=c_2(t)\delta_{ij}$, and $\Gamma^i{}_{0j}=\Gamma^i{}_{j0}=c_3(t)\delta^i_j$, obeying $c_2 c_3 = 0$, $\dot{c}_2 + c_1 c_2 = 0$, and $\dot{c}_3 + c_3^2 - c_1 c_3 = 0$~\cite{Hohmann:2021ast,DAmbrosio:2021pnd}. Solving $\partial_\mu\partial_\nu \xi^\alpha - \Gamma^\lambda{}_{\mu\nu}\partial_\lambda\xi^\alpha = 0$ yields coincident coordinates $(\xi^0,\xi^i)$ ($r^2 \equiv \delta_{ij}\xi^i\xi^j$):
	\begin{enumerate}
		\item \emph{Branch~1} ($c_2=c_3=0$): $\xi^0 = T(t)$ ($\dot{T}=e^{\int c_1\dd t}$), $\xi^i = x^i$, giving homogeneous $\bar{\sigma}(\xi^0),\bar{\phi}(\xi^0)$ and $\bar{N}^i=0$.
		\item \emph{Branch~2} ($c_3=\gamma(t)\neq 0$, $c_2=0$): $\xi^0 = e^{\int\gamma\dd t}$, $\xi^i = \xi^0 x^i$, giving $\bar{h}_{ij}=(a/\xi^0)^2\delta_{ij}$, $\bar{N}=(|\gamma|\xi^0)^{-1}$, $\bar{N}^i=-\xi^i/\xi^0$, and $\theta=-3/\xi^0$.
		\item \emph{Branch~3} ($c_2=\gamma(t)\neq 0$, $c_3=0$): $\xi^0 = s(t)+\frac{1}{2}r^2$ ($\dot{s}=\gamma^{-1}$), $\xi^i = x^i$. In the region $D \equiv 1 - F r^2 > 0$ where constant-$\xi^0$ hypersurfaces are spacelike ($F(s)\equiv \gamma^2/a^2$), $\bar{h}_{ij}=a^2\delta_{ij}-\gamma^2\xi_i\xi_j$, $\bar{N}^i = \frac{F}{D}\xi^i$, $\bar{\sigma}=a^3 D/|\gamma|$, $\bar{\phi}=\bar{\phi}(s)$, and $\theta = [3F - (F^2 + F')r^2]/D^2$ ($F' \equiv \dd F/\dd s$, so $\theta\neq 0$ near $r=0$). Under any tilted spacelike slicing $\tilde{T}=\xi^0+\ell_i\xi^i$, $s = \tilde{T} + \frac{1}{2}|\vec{\ell}|^2 - \frac{1}{2}|\vec{\xi}+\vec{\ell}|^2$ and $\tilde{\sigma} = a^3(1 - F|\vec{\xi}+\vec{\ell}|^2)/|\gamma|$ remain functions of $|\vec{\xi}+\vec{\ell}|^2$, preserving $\bar{w}^i\equiv 0$.
	\end{enumerate}

	\section{Independence of the once-differentiated metric equations}\label{app:check}
	
	The ten covariant metric field equations of $S = -\int\dd^4x\sqrt{-g}\,f(Q)$ read
	\begin{align}
		\cE_{\mu\nu} &\equiv f'(Q)\,\mathring{G}_{\mu\nu} - 2f''(Q)\,P^\alpha{}_{\mu\nu}\partial_\alpha Q \nonumber\\
		&\quad - \frac{1}{2}\big[Q f'(Q)-f(Q)\big]g_{\mu\nu} = 0,
	\end{align}
	where $P^{\alpha\mu\nu} \equiv \frac{1}{2}\partial Q/\partial Q_{\alpha\mu\nu}$. Obtaining four new lower-order relations from differentiating $\cE_{\mu\nu}=0$ once~\cite{Heisenberg:2025fxc} requires combinations $L^{\lambda\mu\nu}\partial_\lambda\cE_{\mu\nu}$ (symmetric in $\mu,\nu$) in which all third metric derivatives $\partial_\alpha\partial_\beta\partial_\gamma g_{\rho\sigma}$ cancel identically. Replacing $\partial_\alpha\partial_\beta\partial_\gamma g_{\rho\sigma} \to k_\alpha k_\beta k_\gamma H_{\rho\sigma}$ for arbitrary $k_\alpha$ and symmetric $H_{\rho\sigma}$, this reads $L^{\mu\nu}(k) E_{\mu\nu} = 0$, where $L^{\mu\nu}(k) \equiv L^{\lambda\mu\nu}k_\lambda$ is linear in $k$, $E_{\mu\nu} = f'(Q)\,G^{(1)}_{\mu\nu}(k,H) - 4 f''(Q)\,B_{\mu\nu}B^{\rho\sigma}H_{\rho\sigma}$, $B_{\mu\nu} \equiv k_\alpha P^\alpha{}_{\mu\nu}$, and $G^{(1)}_{\mu\nu}(k,H)$ is the momentum-space linearized Einstein tensor. Setting $H_{\rho\sigma} = k_\rho\zeta_\sigma + k_\sigma\zeta_\rho$ makes $G^{(1)}_{\mu\nu}$ vanish, leaving $(L^{\mu\nu}B_{\mu\nu})(K_\sigma\zeta^\sigma) = 0$ with $K_\sigma(k) \equiv k^\rho B_{\rho\sigma}$. Whenever $K_\sigma(k)\not\equiv 0$, this forces $L^{\mu\nu}B_{\mu\nu} = 0$ and thus $L^{\mu\nu}G^{(1)}_{\mu\nu}(k,H) = 0$ for all $H_{\rho\sigma}$. For non-null $k_\mu$, $G^{(1)}_{\mu\nu}$ has rank six, so its null space is spanned by $k^\mu G^{(1)}_{\mu\nu} = 0$, giving $L^{\mu\nu}(k) = \frac{1}{2}(k^\mu a^\nu + k^\nu a^\mu)$. Each diagonal entry $L^{\mu\mu}=k^\mu a^\mu$ (no sum) is linear in $k$ and vanishes for all non-null $k$ with $k^\mu=0$. It is therefore a constant multiple of $k^\mu$, so each $a^\mu$ is independent of $k$. Substituting back gives $a^\nu K_\nu(k) = 0$.
	
	At the origin of Eq.~\eqref{eq:bg-slice} (where $\bar{g}_{\mu\nu}=\eta_{\mu\nu}$ and the only nonzero first metric derivatives are $\partial_z\bar{g}_{00}=2\epsilon$, $\partial_t\bar{g}_{0x}=-(2\alpha)^{-1}$, and $\partial_t\bar{g}_{0z}=-\epsilon^{-1}$), direct evaluation yields
	\begin{align}
		K_0 &= \left(-\frac{k_1}{8\alpha} + \frac{\epsilon^2-1}{4\epsilon}k_3\right)k_0, \nonumber\\
		K_a &= \left(\frac{k_1}{8\alpha} + \frac{\epsilon^2+1}{4\epsilon}k_3\right)k_a \qquad (a=1,2), \nonumber\\
		K_3 &= -\frac{\epsilon}{4}(k_0^2+k_1^2+k_2^2) + \frac{k_3^2}{4\epsilon} + \frac{k_1 k_3}{8\alpha}.
		\label{eq:K-origin}
	\end{align}
	The $4\times 4$ coefficient matrix $C$ of $(K_0,K_1,K_2,K_3)$ with respect to $(k_0 k_1, k_1 k_2, k_0^2, k_1^2)$ has $\det C = \epsilon/(2048\alpha^3) \neq 0$, forcing $a^\nu = 0$ and $L^{\lambda\mu\nu}\equiv 0$. All forty once-differentiated equations are thus linearly independent in the third derivatives in a neighborhood of the origin, so no four additional lower-order relations arise at this step.
	
	\clearpage
	\onecolumngrid
	\begin{center}
		\textbf{\large Supplemental Material for ``Dynamical degrees of freedom in nonlinear $f(Q)$ gravity''}
	\end{center}
	\vspace{0.5em}
	\twocolumngrid
	
	\setcounter{equation}{0}
	\setcounter{section}{0}
	\renewcommand{\theequation}{S\arabic{equation}}

		\emph{Perturbations on the inhomogeneous slice.}---In this Supplemental Material, we present the background consistency check and the quadratic perturbation expansion on the inhomogeneous initial slice in~Eq.~(16) of the main text for $f(Q) = Q + \frac{1}{2}Q^2$.
	
	Performing the Legendre transform $K_{ij}\to\pi^{ij}$ and setting $N=\sqrt{h}/\sigma$ in Eq.~(3) of the main text yields the phase space Lagrangian density $\cL_{\rm ps} = \cL_{\rm kin} + \cL_{\rm pot}$, with
	\begin{align}
		\cL_{\rm kin} &= \pi^{ij}\dot{h}_{ij} + \sigma\left[(\partial_i N^i)\dot{\phi} - (\partial_i\phi)\dot{N}^i\right], \label{eq:SM-Lkin}\\
		\cL_{\rm pot} &= -\frac{1}{\sigma\phi}\left(\pi_{ij}\pi^{ij}-\frac{1}{2}\pi^2\right) + N^i J_i - \sigma X^i\partial_i\phi \nonumber\\
		&\quad + \frac{h}{\sigma}\left[\phi\,\cR + \frac{1}{2}(\phi-1)^2 - U^i\partial_i\phi\right].
		\label{eq:SM-Lpot}
	\end{align}
	On the $t=0$ slice in Eq.~(16) of the main text, we denote $\bar{\sigma}_0 \equiv \bar{\sigma}|_0$, $\bar{\phi}_0 \equiv \bar{\phi}|_0$, $\bar{q}_0 \equiv \bar{\phi}_0 - 1$, $a_i \equiv \partial_i \bar{\phi}_0$, and $e_i \equiv \delta_i^z$. Varying $\cL_{\rm ps}$ with respect to $\pi^{ij}$ directly gives $\bar{\dot{h}}_{ij}|_0 = 0$ since $\bar{\pi}^{ij}|_0 = \bar{N}^i|_0 = 0$, while varying with respect to $N^i$ gives $\bar{\dot{\sigma}}|_0\,\partial_i\bar{\phi}_0 - \bar{\dot{\phi}}|_0\,\partial_i\bar{\sigma}_0 = 0$, which forces $\bar{\dot{\sigma}}|_0 = \bar{\dot{\phi}}|_0 = 0$ because $\nabla\bar{\phi}_0$ and $\nabla\bar{\sigma}_0$ are nonparallel ($\bar{w}^i|_0 \neq 0$). Varying Eq.~\eqref{eq:SM-Lpot} with respect to $h_{ij}$ yields
	\begin{align}
		\bar{\dot{\pi}}^{ij}\big|_0 &= \frac{\bar{q}_0^2}{2\bar{\sigma}_0}\delta^{ij} - \frac{2\epsilon^2 \bar{\phi}_0}{\bar{\sigma}_0^3}(\delta^{ij} - e^i e^j) \nonumber\\
		&\quad - \frac{\epsilon}{2\bar{\sigma}_0^2}(a^i e^j + e^i a^j),
		\label{eq:SM-pidot}
	\end{align}
	whose divergence $\partial_i\bar{\dot{\pi}}^{ij}|_0 = (\frac{\bar{q}_0}{\bar{\sigma}_0} - \frac{\epsilon^2}{\bar{\sigma}_0^3})a^j - \frac{\epsilon(\beta+\bar{q}_0^2)}{2\bar{\sigma}_0^2}e^j$ is orthogonal to $\bar{w}^j|_0$. Combined with the $\sigma$- and $\phi$-equations, $a_i\bar{\dot{N}}^i|_0 = -\bar{q}_0^2/(2\bar{\sigma}_0^2)$ and $\epsilon\bar{\dot{N}}^z|_0 = -\bar{q}_0/\bar{\sigma}_0$, preservation of the secondary constraint reduces to $\bar{\dot{\Psi}}|_0 = 2\alpha\epsilon\beta\bar{\sigma}_0\,\bar{\dot{N}}^y|_0 = 0$, uniquely fixing
	\begin{equation}
		\bar{\dot{N}}^i\big|_0 = \left(-\frac{\bar{q}_0^2}{2\alpha\bar{\sigma}_0^2},\; 0,\; -\frac{\bar{q}_0}{\epsilon\bar{\sigma}_0}\right), \qquad \partial_j\bar{\dot{N}}^j\big|_0 \equiv 0.
		\label{eq:SM-Ndot}
	\end{equation}
	
	Expanding Eq.~\eqref{eq:SM-Lkin} to second order at general $(t,\vec{x})$ on $X^I \equiv (\delta\sigma,\delta\phi,\delta N^1,\delta N^2,\delta N^3)^{\mathsf{T}}$ and integrating $\bar{\sigma}(\partial_i\delta N^i)\delta\dot{\phi}$ by parts in space and time gives (up to total derivatives)
	\begin{equation}
		\cL_{\rm kin}^{(2)} = \delta\pi^{ij}\delta\dot{h}_{ij} + \frac{1}{2}X^{\mathsf{T}}\Omega\dot{X} - \frac{1}{2}X^{\mathsf{T}}\dot{S}_M X + \cL_{\rm ind}^{(2)},
		\label{eq:SM-Lkin2}
	\end{equation}
	where $\cL_{\rm ind}^{(2)} = \bar{\dot{\sigma}}\,\delta N^i\partial_i\delta\phi + \bar{\dot{\phi}}\,\delta\sigma\partial_i\delta N^i - \bar{\dot{N}}^i\,\delta\sigma\partial_i\delta\phi$, $S_M \equiv \frac{1}{2}(M+M^{\mathsf{T}})$, and $\Omega \equiv M - M^{\mathsf{T}}$, with $M$ defined by
	\begin{align}
		X^{\mathsf{T}}M\dot{X} &= \theta\,\delta\sigma\,\delta\dot{\phi} - (\partial_i\bar{\phi})\,\delta\sigma\,\delta\dot{N}^i \nonumber\\
		&\quad - (\partial_i\bar{\sigma})\,\delta N^i\,\delta\dot{\phi},
		\label{eq:SM-M}
	\end{align}
	and $\theta \equiv \partial_k\bar{N}^k$. The antisymmetric matrix $\Omega$ has the same block form as Eq.~(7) of the main text (with $\theta$, $-\partial_j\bar{\phi}$, and $\partial_j\bar{\sigma}$). At $t=0$, $\dot{\Omega}|_0 = \dot{S}_M|_0 = 0$, while $-\bar{\dot{N}}^i|_0 q_1\partial_i q_2$ survives in $\cL_{\rm ind}^{(2)}|_0$.
	
	We define the new variables $Y \equiv (q_1, p_1, q_2, p_2, \eta)^{\mathsf{T}}$ via the invertible linear field redefinition
	\begin{align}
		q_1 &= \delta\sigma, \qquad p_1 = (\partial_i\bar{\phi})\,\delta N^i, \qquad \eta = \delta N^y, \nonumber\\
		q_2 &= \delta\phi, \qquad p_2 = -(\partial_i\bar{\sigma})\,\delta N^i + \theta\,\delta\sigma.
		\label{eq:SM-var}
	\end{align}
	The coefficients in Eq.~\eqref{eq:SM-var} have vanishing time derivatives at $t=0$ since $\partial_i\bar{\dot{\phi}}|_0 = \partial_i\bar{\dot{\sigma}}|_0 = \dot{\theta}|_0 = 0$. The algebraic inverse at $t=0$ reads
	\begin{equation}
		\delta N^x = \frac{1}{\alpha}(p_1 - \beta y\,\eta), \quad \delta N^y = \eta, \quad \delta N^z = -\frac{1}{\epsilon}p_2.
		\label{eq:SM-inv}
	\end{equation}
	Defining $\cV(h_{ij},\sigma,\phi) \equiv \frac{\det h_{ij}}{\sigma}[\phi\,\cR + \frac{1}{2}(\phi-1)^2 - U^i\partial_i\phi]$ and letting $[\,\cdot\,]_{\tau^2}$ extract the $\tau^2$ Taylor coefficient, we set
	\begin{align}
		\Delta_2\cV &\equiv \big[\cV(\delta_{ij}+\tau\delta h_{ij}, \bar{\sigma}_0+\tau q_1, \bar{\phi}_0+\tau q_2) \nonumber\\
		&\qquad - \cV(\delta_{ij}, \bar{\sigma}_0+\tau q_1, \bar{\phi}_0+\tau q_2)\big]_{\tau^2}.
	\end{align}
	Substituting Eq.~\eqref{eq:SM-inv} into Eq.~\eqref{eq:SM-Lpot} and eliminating $\eta_* = (\beta\bar{\sigma}_0)^{-1}J_w$, the reduced quadratic Hamiltonian in Eq.~(18) of the main text is $\cH_{\rm eff}^{(2)}|_0 = \cH_{\rm grav}^{(2)} + \cH_{\rm mix}^{(2)} + \cH_{\rm extra}^{(2)} - (\beta\bar{\sigma}_0)^{-1}J_w^2$, where
	\begin{align}
		\cH_{\rm grav}^{(2)} + \cH_{\rm mix}^{(2)} &= \frac{1}{\bar{\sigma}_0\bar{\phi}_0}\left(\delta\pi_{ij}\delta\pi^{ij} - \frac{1}{2}\delta\pi^2\right) \nonumber\\
		&\quad - \frac{2}{\alpha}p_1\partial_i\delta\pi^{ix} + \frac{2}{\epsilon}p_2\partial_i\delta\pi^{iz} - \Delta_2\cV, \label{eq:SM-Hgrav}\\
		\cH_{\rm extra}^{(2)} &= -\frac{1}{2\bar{\sigma}_0}\left(q_2 - \frac{\bar{q}_0}{\bar{\sigma}_0}q_1\right)^2 - \frac{\bar{q}_0^2}{2\alpha\bar{\sigma}_0^2}q_1\partial_x q_2 \nonumber\\
		&\quad - \frac{\bar{q}_0}{\epsilon\bar{\sigma}_0}q_1\partial_z q_2 - \frac{\bar{\sigma}_0}{\epsilon}(p_1\partial_z p_2 - p_2\partial_z p_1).
		\label{eq:SM-Hextra}
	\end{align}
	Note that $p_2$ enters $\cH_{\rm eff}^{(2)}|_0$ strictly linearly, reflecting the general unboundedness proved in Eqs.~(14)--(15) of the main text.
	
\end{document}